\documentclass[journal]{IEEEtran}
\usepackage{cite}
\usepackage{amsmath,amssymb,amsfonts,amsthm}
\usepackage{graphicx}
\usepackage{booktabs}
\usepackage{bm}
\usepackage{algorithm}
\usepackage{algpseudocode}

\usepackage{textcomp}
\usepackage{xcolor}
\usepackage{tikz}
\usetikzlibrary{shapes.geometric,arrows.meta,positioning,fit,backgrounds,calc}
\usepackage[hidelinks]{hyperref}

\newtheorem{proposition}{Proposition}
\newtheorem{definition}{Definition}
\newtheorem{corollary}{Corollary}
\newcommand{\h}{\mathbf{h}}
\newcommand{\y}{\mathbf{y}}
\newcommand{\n}{\mathbf{n}}
\newcommand{\Rh}{\mathbf{R}_{\h}}
\newcommand{\I}{\mathbb{I}}
\newcommand{\E}{\mathbb{E}}
\newcommand{\CN}{\mathcal{CN}}
\DeclareMathOperator{\tr}{tr}
\DeclareMathOperator{\MMSE}{MMSE}
\newcommand{\compactdisplays}{\setlength{\abovedisplayskip}{3pt plus 1pt minus 1pt}\setlength{\belowdisplayskip}{3pt plus 1pt minus 1pt}\setlength{\abovedisplayshortskip}{2pt plus 1pt}\setlength{\belowdisplayshortskip}{2pt plus 1pt}}

\begin{document}

\title{An Information-Theoretic Perspective on Cooperative and Independent Orchestration: A~3GPP Channel-Estimation Case Study}

\author{I.~Zakir~Ahmed,~\IEEEmembership{Senior Member,~IEEE,}
        and~Hamid~Sadjadpour,~\IEEEmembership{Senior Member,~IEEE}%
\thanks{The authors are with the Department of Electrical and Computer Engineering, University of California, Santa Cruz, CA 95064 USA (e-mail: fishaqba@ucsc.edu; hamid@ucsc.edu).}%
}


\maketitle

\begin{abstract}
Receivers and vehicular radio-resource pipelines increasingly orchestrate several specialized estimators---``agents''---that run \emph{independently} or \emph{cooperate} by sharing intermediate data and fusing outputs. We ask when cooperation pays off on \emph{both} accuracy and compute. We derive an information-theoretic criterion from three quantities---the cooperation information gain, the co-information separating redundancy from synergy, and a cost-normalized efficiency. The theory splits cooperation into regimes: fusing functions of a \emph{common} observation cannot beat a sufficient statistic, so the gain is bounded by the sufficiency deficit of the best agent; cooperation is nevertheless worthwhile to resolve nuisance parameters and to share computation; \emph{partitioned} observations make cooperation strictly beneficial; and channel aging leaves these conclusions intact while miscalibrating fixed fusion weights. The theoretical underpinnings based on the proposed information-theoretic measures are mathematically formulated and proved. The multi-agent orchestration of 3GPP channel estimators is used as a case study to exemplify these underpinnings, with independent and cooperating agents evaluated, and the simulation results presented agree with the proposed theoretical foundations.
\end{abstract}


\section{Introduction}
There are many pilot-aided channel estimation algorithms and none is uniformly best: least-squares (LS) interpolation~\cite{coleri} is cheap but only performs well at high SNR; DFT-based windowing~\cite{zhaohuang} suppresses out-of-delay noise but leaks for off-grid taps; linear minimum-mean-square-error (LMMSE) estimators and their low-rank and robust variants~\cite{edfors,licimini,vandebeek} are statistically optimal for a known covariance and noise level; and learned denoisers~\cite{soltani} help at low SNR. Practical receivers, and the radio-resource functions of vehicular networks, therefore couple several estimators into one pipeline. An orchestrator may run them \emph{independently}---each produces an estimate, and the pipeline selects or reports one---or let them \emph{cooperate} by sharing intermediate quantities (a factorization, a noise-variance estimate) and fusing outputs. Independence makes the bank embarrassingly parallel and robust, as our earlier work on independent orchestration of eight 3GPP channel estimators showed~\cite{ahmed2026orch}; cooperation avoids redundant work and can resolve quantities a lone agent cannot. Cooperation is often assumed beneficial, but it costs communication and compute, and its accuracy benefit is frequently negligible. The practical question is quantitative: \emph{when does cooperation help, on accuracy and on speed, and how does mobility change the answer?}

We answer with a theory and a use case. The theory (Sections~\ref{sec:model}--\ref{sec:decision}) is an information-theoretic criterion for the cooperate-or-not decision, with propositions that cover common and partitioned observations, nuisance parameters, shared computation and channel aging. The use case (Section~\ref{sec:usecase}) is the orchestration of a bank of 3GPP channel estimators on Urban-Macro (UMa) channels, in which every empirical mechanism is predicted by the theory. Our contributions are:
\begin{enumerate}
\item The cooperation information gain $G$, the co-information $\Omega$ and the cost-normalized efficiency $\Lambda$, with the operational threshold $\kappa^\star=1+G/I_{\mathrm{indep}}$ (Section~\ref{sec:measures}, \ref{sec:decision}).
\item A \emph{sufficiency-collapse} result with a quantitative corollary, $G\le\delta$, where $\delta$ is the sufficiency deficit of the best agent: cooperative output fusion can only recover information the best single agent fails to use (Proposition~\ref{prop:suff}, Corollary~\ref{cor:deficit}).
\item A nuisance-cooperation gain and a diversity gain under partitioned observations (Propositions~\ref{prop:nuisance}, \ref{prop:div}), and a \emph{channel-aging} result showing that mobility does not create a fusion gain but miscalibrates fixed fusion weights (Proposition~\ref{prop:aging}).
\item A Gaussian Sionna validation of each claim (Section~\ref{sec:validation}).
\item A use case on a UMa estimator bank (Section~\ref{sec:usecase}) with a new bridge experiment that isolates when fusion helps, a Doppler stress-test up to $120$~m/s, and a meta-orchestration policy derived from $\kappa^\star$ (Section~\ref{sec:meta}).
\end{enumerate}

\section{Positioning}
The OFDM channel estimators used here are classical~\cite{coleri,zhaohuang,edfors,licimini,vandebeek}, and the learned denoiser follows~\cite{soltani}; none of this is new. What the paper adds is a way of reasoning about \emph{combinations} of such estimators. Three strands meet. First, estimation theory says that a posterior mean is a sufficient statistic~\cite{kay} under certain conditions and that processing cannot create information~\cite{coverthomas}; we turn these facts into a bound on what fusing a bank of estimators can achieve (Corollary~\ref{cor:deficit}). Second, multivariate information theory separates redundancy from synergy~\cite{mcgill,pid}; we use co-information as a diagnostic and show that the quantity that actually decides cooperation is the gain $G$, not $\Omega$. Third, systems practice treats the choice between running estimators independently or sharing work as an engineering convention; we make it a measurable decision by adding a cost model. Our earlier work~\cite{ahmed2026orch} treated every estimator as an \emph{independent} agent: a condition-adaptive dispatcher picked the validation-best of eight estimators per operating condition, tracked the per-realization oracle within $1.07$~dB, and scaled nearly as $1/K$ with $K$ data-parallel workers. It did not allow agents to share data or fuse outputs; the present paper supplies that missing cooperative side and the criterion for choosing between the two. The use case is deliberately generic---3GPP channels generated with Sionna~\cite{sionna,tr38901}---so that every claim can be reproduced.

\section{System Model}\label{sec:model}
Let $\h\in\mathbb{C}^N$ be the channel frequency response and $\mathcal{P}$ the pilot set. We assume $\h\sim\CN(\bm 0,\Rh)$ with covariance $\Rh=\E[\h\h^{H}]$, and a noisy pilot observation is
\begin{equation}
\y=\h_{\mathcal P}+\n,\qquad \n\sim\CN(\bm 0,\sigma^2\I),
\label{eq:obs}
\end{equation}
with SNR $=\tr(\Rh)/(N\sigma^2)$. (When $\mathcal P$ is all tones, $\y=\h+\n$.) An \emph{agent} $k$ produces a statistic $T_k=g_k(\mathcal{D}_k)$ of the data $\mathcal{D}_k$ available to it. The bank contains LS ($T=\y$ interpolated); DFT windowing, which keeps the first $L$ delay bins of $\mathbf g=\mathrm{IDFT}(\y)$~\cite{zhaohuang}; the LMMSE family
\begin{equation}
\mathbf W(\sigma^2)=\mathbf R_{ap}\big(\mathbf R_{pp}+\sigma^2\I\big)^{-1},\qquad \hat\h=\mathbf W\y,
\label{eq:lmmse}
\end{equation}
with $\mathbf R_{pp}=\Rh[\mathcal P,\mathcal P]$, $\mathbf R_{ap}=\Rh[:,\mathcal P]$, its SVD-truncated~\cite{edfors} and robust~\cite{licimini} variants; and a convolutional denoiser~\cite{soltani}. Two \emph{information regimes} are distinguished: \textbf{common observation} (every $\mathcal D_k$ is a function of one shared $\y$) and \textbf{partitioned observation} (the $\mathcal D_k$ are different linear measurements of $\h$, e.g.\ interleaved pilot combs or distinct antennas).

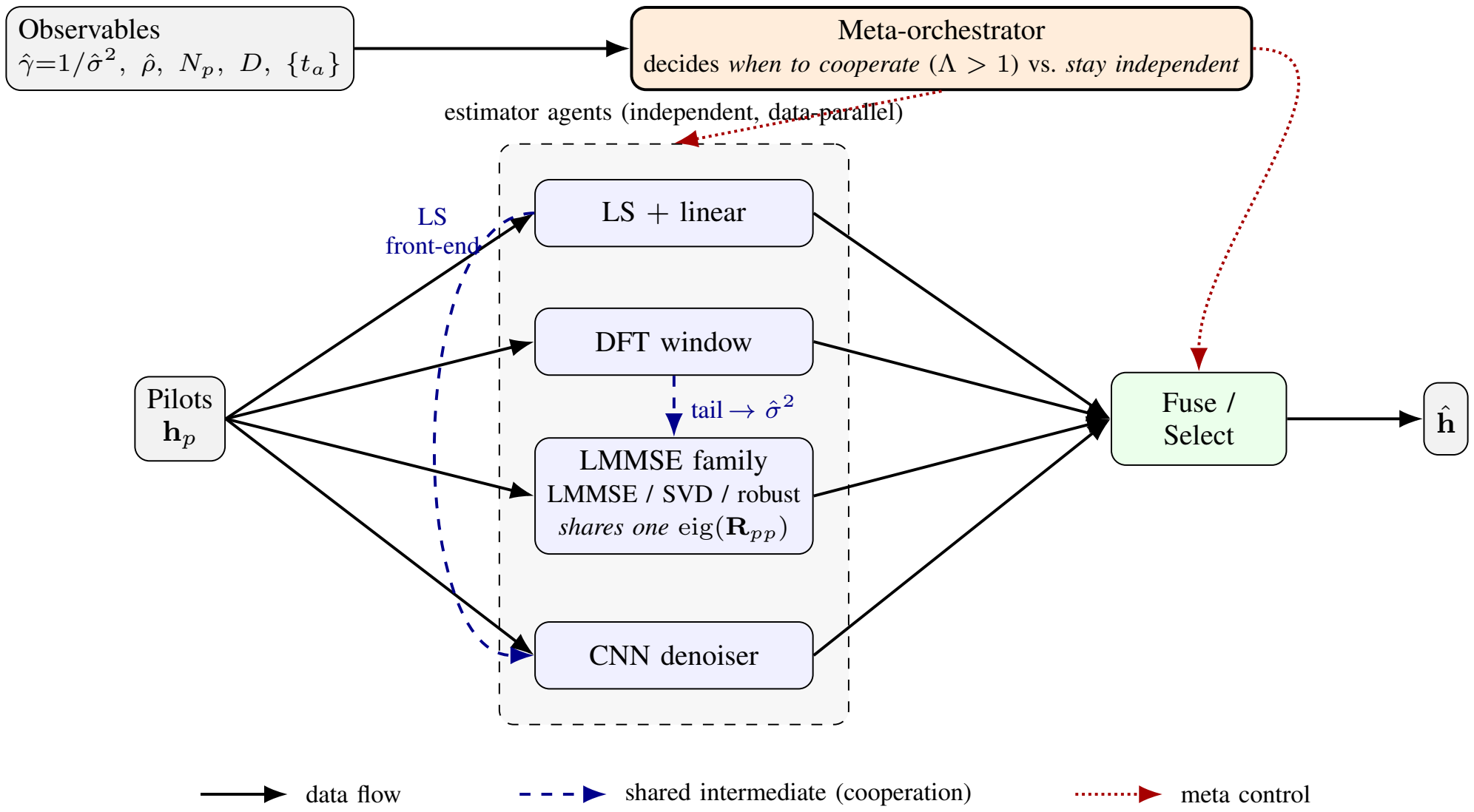
\begin{figure*}[t]
\centering
\scalebox{0.92}{%
\begin{tikzpicture}[
  font=\footnotesize,
  agent/.style={draw,rounded corners,minimum height=6.5mm,minimum width=27mm,align=center,fill=blue!6},
  meta/.style={draw,thick,rounded corners,minimum height=8mm,align=center,fill=orange!14},
  io/.style={draw,rounded corners,minimum height=7mm,align=center,fill=black!5},
  op/.style={draw,rounded corners,minimum height=9mm,minimum width=17mm,align=center,fill=green!8},
  flow/.style={-Latex,thick},
  share/.style={-Latex,dashed,thick,blue!55!black},
  ctrl/.style={-Latex,densely dotted,thick,red!65!black},
]
\node[io,align=left] (obs) at (0,4.6) {Observables\\{\scriptsize $\hat\gamma{=}1/\hat\sigma^2,\ \hat\rho,\ N_p,\ D,\ \{t_a\}$}};
\node[meta] (meta) at (7.4,4.6) {Meta-orchestrator\\{\scriptsize decides \emph{when to cooperate} ($\Lambda>1$) vs.\ \emph{stay independent}}};
\node[io] (hp) at (0,1.0) {Pilots\\$\mathbf{h}_p$};
\node[agent] (ls)    at (4.8,3.0)  {LS $+$ linear};
\node[agent] (dft)   at (4.8,1.75) {DFT window};
\node[agent] (lmmse) at (4.8,0.25) {LMMSE family\\{\scriptsize LMMSE / SVD / robust}\\{\scriptsize\itshape shares one $\mathrm{eig}(\mathbf{R}_{pp})$}};
\node[agent] (cnn)   at (4.8,-1.3){CNN denoiser};
\begin{scope}[on background layer]
\node[draw,dashed,rounded corners,fill=black!3,fit=(ls)(dft)(lmmse)(cnn),
      inner sep=3.4mm,label={[anchor=south,yshift=0.5mm,font=\scriptsize]north:estimator agents (independent, data-parallel)}] (bank) {};
\end{scope}
\node[op] (fs)  at (9.9,1.0) {Fuse /\\Select};
\node[io] (out) at (12.3,1.0) {$\hat{\mathbf{h}}$};
\foreach \a in {ls,dft,lmmse,cnn}{\draw[flow] (hp.east) -- (\a.west);}
\foreach \a in {ls,dft,lmmse,cnn}{\draw[flow] (\a.east) -- (fs.west);}
\draw[flow] (fs) -- (out);
\draw[share] (ls.west) to[out=180,in=180,looseness=0.75] node[left,align=center,font=\scriptsize,pos=0.12]{LS\\front-end} (cnn.west);
\draw[share] (dft.south) -- node[right=1pt,font=\scriptsize]{tail\,$\to\hat\sigma^2$} (lmmse.north);
\draw[flow] (obs.east) -- (meta.west);
\draw[ctrl] (meta.south) -- (bank.north);
\draw[ctrl] (meta.east) to[out=0,in=90] (fs.north);
\begin{scope}[shift={(0.2,-2.65)}]
  \draw[flow] (0,0) -- (0.85,0); \node[right,font=\scriptsize] at (0.9,0) {data flow};
  \draw[share] (3.1,0) -- (3.95,0); \node[right,font=\scriptsize] at (4.0,0) {shared intermediate (cooperation)};
  \draw[ctrl] (8.5,0) -- (9.35,0); \node[right,font=\scriptsize] at (9.4,0) {meta control};
\end{scope}
\end{tikzpicture}}
\caption{Multi-agent channel-estimation architecture. Independent, data-parallel agents (solid) may cooperate by sharing intermediates (dashed): the LS front-end feeds the CNN, one eigendecomposition of $\mathbf R_{pp}$ serves the LMMSE family, and the DFT tail supplies a blind $\hat\sigma^2$. A meta-orchestrator (dotted) reads observable factors and decides when to cooperate.}
\label{fig:arch}
\end{figure*}

Fig.~\ref{fig:arch} shows the architecture. The agents run independently and data-parallel on the pilot LS estimate (solid), may \emph{share} intermediates (dashed), and a meta-orchestrator reads observable factors and decides which cooperation to enable (dotted, Section~\ref{sec:meta}).

\section{Information-Theoretic Measures}\label{sec:measures}
For jointly circularly-symmetric Gaussian variables, $I(\h;T)=\log_2\det\Rh-\log_2\det\bm\Sigma_{\h|T}$ (bits, for nonsingular $\Rh$; the general form for linear-Gaussian $T$ is \eqref{eq:closed}) with $\bm\Sigma_{\h|T}$ the posterior covariance, and $\MMSE(T)=\tr(\bm\Sigma_{\h|T})$.

\begin{definition}[Cooperation information gain]
The cooperation information gain is
\begin{equation*}
G\triangleq I(\h;T_{1:K})-\max_k I(\h;T_k)\ \ge 0 ,
\end{equation*}
the extra information unlocked by processing all agents jointly versus the best single agent. Note that $G$ is non-negative by monotonicity of mutual information.
\end{definition}
\begin{definition}[Co-information]
For $K{=}2$, the co-information is
\begin{equation*}
\Omega\triangleq I(\h;T_1)+I(\h;T_2)-I(\h;T_1,T_2),
\end{equation*}
where $\Omega>0$ is \emph{redundancy} and $\Omega<0$ \emph{synergy}~\cite{mcgill,pid}. For $K>2$, the aggregate redundancy is
\begin{equation*}
R\triangleq\sum_{k}I(\h;T_k)-I(\h;T_{1:K}).
\end{equation*}
\end{definition}

\begin{proposition}[Sufficiency collapse]\label{prop:suff}
If $T_k=g_k(\y)$ for a common $\y$, then
\begin{equation*}
I(\h;T_{1:K})\le I(\h;\y),
\end{equation*}
with equality iff the agents jointly retain a sufficient statistic for $\h$. Hence cooperative output fusion cannot reduce the MMSE below that of $\y$:
\begin{equation*}
\MMSE(T_{1:K})\ge\MMSE(\y).
\end{equation*}
\end{proposition}
\begin{proof}
\compactdisplays
Because every $T_k$ is a function of $\y$, $\h\to\y\to(T_1,\dots,T_K)$ is a Markov chain, and the data-processing inequality~\cite{coverthomas} gives the inequality of the proposition. Under \eqref{eq:obs} with Gaussian $\h$ the posterior mean $\hat{\h}$ is sufficient~\cite{kay} because the posterior covariance does not depend on $\y$. Any agent retaining it attains equality in that inequality.
\begin{align}
\hat{\h}&\triangleq\E[\h|\y]=\mathbf R_{ap}\big(\mathbf R_{pp}+\sigma^2\I\big)^{-1}\y
\label{eq:postmean}\\
&=\Rh\big(\Rh+\sigma^2\I\big)^{-1}\y\qquad(\mathcal P\ \text{all tones}),\nonumber\\
\E[\h|T_{1:K}]&=\E[\h|\y]\qquad(\hat{\h}\ \text{retained}).
\label{eq:Etk}
\end{align}
Since $\E[\h|T_{1:K}]$ is in general a function of $\y$ and the posterior mean minimizes the MSE, the stated MMSE bound follows.
\end{proof}
\begin{corollary}[Sufficiency deficit]\label{cor:deficit}
\hfill\break For $\delta\triangleq I(\h;\y)-\max_k I(\h;T_k)\ge0$, we have $0\le G\le\delta$.
\par\vspace{\baselineskip}\noindent{\upshape In particular $G=0$ if the best agent is sufficient, as the LMMSE agent is when $\h$ is Gaussian and $\Rh$ and $\sigma^2$ are known. For a non-Gaussian channel the linear LMMSE statistic is not sufficient and $\delta>0$. Hence, a non-linear agent can exploit a part of $\delta$ while a \emph{linear} fusion of \emph{linear} agents remains a linear estimator and cannot beat LMMSE.}
\end{corollary}

\begin{proposition}[Nuisance cooperation gain]\label{prop:nuisance}
\compactdisplays
The sufficient statistic depends on $\eta=\sigma^2$. A lone agent must estimate $\eta$ from the data it also uses for $\h$ and a partner observing a noise-informative statistic (a channel-free subspace) forms $\hat\eta_{\mathrm{coop}}$. Let $\mathbf R_{pp}=\mathbf U\bm\Lambda\mathbf U^{H}$ with eigenvalues $\lambda_i$ and define
\begin{equation*}
\mu_i=\|\mathbf R_{ap}\mathbf u_i\|^2 ,
\end{equation*}
so that $\mu_i=\lambda_i^2$ when $\mathcal P$ is all tones and $\mu_i\ge\lambda_i^2$ in general. For a noise level $\hat\eta$ that is \emph{independent of} $\y$, the LMMSE filter with $\hat\eta$ in place of $\sigma^2$ has an excess MSE that is non-negative and zero iff $\hat\eta=\sigma^2$.
\begin{equation*}
\Delta(\hat\eta)=\sum_i\frac{\mu_i\,(\hat\eta-\sigma^2)^2}{(\lambda_i+\hat\eta)^2(\lambda_i+\sigma^2)}\ \ge0 
\end{equation*}
Consequently, the MSEs are ordered whenever the cooperative noise estimate has no larger expected excess MSE than the lone one:
\begin{align*}
&\E\,\Delta(\hat\eta_{\mathrm{coop}})\le\E\,\Delta(\hat\eta_{\mathrm{lone}})\\
\Longrightarrow\quad&\MMSE_{\mathrm{oracle}}\le\MMSE_{\mathrm{coop}}\le\MMSE_{\mathrm{lone}} .
\end{align*}
This holds whenever $\hat\eta_{\mathrm{coop}}$ lies between $\sigma^2$ and $\hat\eta_{\mathrm{lone}}$ almost surely, since $\Delta$ increases as $\hat\eta$ moves away from $\sigma^2$ on either side. The benefit is the MSE gain
\begin{equation*}
\E\,\Delta(\hat\eta_{\mathrm{lone}})-\E\,\Delta(\hat\eta_{\mathrm{coop}})\ \ge0
\end{equation*}
under the condition above. It is not an information gain $G$ and does not enter $\kappa^\star$.
\end{proposition}
\begin{proof}
\compactdisplays
The filter $\mathbf W(\hat\eta)=\mathbf R_{ap}(\mathbf R_{pp}+\hat\eta\I)^{-1}$ differs from the optimum $\mathbf W(\sigma^2)$. Define $\mathbf D\triangleq\mathbf W(\hat\eta)-\mathbf W(\sigma^2)$. For $\hat\eta\perp\y$, the excess MSE evaluated in the eigenbasis of $\mathbf R_{pp}$ is
\begin{align}
\Delta(\hat\eta)&=\tr\big[\mathbf D(\mathbf R_{pp}+\sigma^2\I)\mathbf D^{H}\big]\nonumber\\
&=\sum_i\mu_i\Big(\frac1{\lambda_i+\hat\eta}-\frac1{\lambda_i+\sigma^2}\Big)^{2}(\lambda_i+\sigma^2)\nonumber\\
&=\sum_i\frac{\mu_i(\hat\eta-\sigma^2)^2}{(\lambda_i+\hat\eta)^2(\lambda_i+\sigma^2)},
\label{eq:p2b}
\end{align}
which is the stated excess MSE. \emph{Per-mode check:} for a mode of signal variance $\lambda$ in noise $\sigma^2$, a gain $g=\lambda/(\lambda+\hat\eta)$ has error $(1-g)^2\lambda+g^2\sigma^2=(\hat\eta^2\lambda+\lambda^2\sigma^2)/(\lambda+\hat\eta)^2$. Therefore, its excess over the optimum is
\begin{equation}
\Delta_\lambda\triangleq\frac{\hat\eta^2\lambda+\lambda^2\sigma^2}{(\lambda+\hat\eta)^2}-\frac{\lambda\sigma^2}{\lambda+\sigma^2}=\frac{\lambda^2(\hat\eta-\sigma^2)^2}{(\lambda+\hat\eta)^2(\lambda+\sigma^2)},
\label{eq:p2c}
\end{equation}
which is the stated excess MSE for $\mu_i=\lambda_i^2$ (the numerator identity was checked symbolically). To prove {monotonicity,} we observe that with
\begin{align}
g_i(\hat\eta)&=\frac{\hat\eta-\sigma^2}{\lambda_i+\hat\eta},\qquad g_i(\sigma^2)=0,
\label{eq:p2d}\\
g_i'(\hat\eta)&=\frac{\lambda_i+\sigma^2}{(\lambda_i+\hat\eta)^2}>0,\nonumber\\
\Delta(\hat\eta)&=\sum_i\frac{\mu_i}{\lambda_i+\sigma^2}\,g_i(\hat\eta)^2,
\label{eq:p2e}
\end{align}
$\Delta$ increases as $\hat\eta$ moves away from $\sigma^2$ on either side, which gives the stated sufficient condition stated in the proposition. Taking expectations over $\hat\eta$, the stated ordering follows from the stated condition because
\begin{equation}
\MMSE(\hat\eta)=\MMSE_{\mathrm{oracle}}+\E\,\Delta(\hat\eta).\qedhere
\end{equation}
\end{proof}
A delay-domain agent owns channel-free delay bins and estimates $\sigma^2$ there essentially unbiasedly when the channel is delay-limited and independently of the in-window bins. Therefore,  the independence assumption of Proposition~\ref{prop:nuisance} is met. A frequency-domain LMMSE agent has no such observable, so sharing $\hat\sigma^2$ is a genuine cooperative act.

\begin{proposition}[Diversity gain]\label{prop:div}
Let $T_1=\mathbf A_1\h+\n_1$ and $T_2=\mathbf A_2\h+\n_2$ with independent noises $\n_k\sim\CN(\bm 0,\sigma_k^2\I)$, and put
\begin{equation*}
\mathbf B_k=\frac{\mathbf A_k^{H}\mathbf A_k}{\sigma_k^2},\qquad
\bm\Sigma_{\h|T_k}=\big(\Rh^{-1}+\mathbf B_k\big)^{-1}
\end{equation*}
(for singular $\Rh$ read $\bm\Sigma_{\h|T_k}=\Rh(\I+\mathbf B_k\Rh)^{-1}$). Then
\begin{align*}
G&=\min\big\{I(\h;T_2|T_1),\,I(\h;T_1|T_2)\big\},\\
I(\h;T_j|T_i)&=\log_2\det\!\big(\I+\bm\Sigma_{\h|T_i}\mathbf B_j\big).\nonumber
\end{align*}
so $G=I(\h;T_2|T_1)$ when $T_1$ is the better agent, $I(\h;T_1)\ge I(\h;T_2)$. If $\mathbf A_1\Rh\ne\bm0$ and $\mathbf A_2\Rh\ne\bm0$, then
\begin{equation*}
G>0\qquad\text{and}\qquad\MMSE(T_1,T_2)<\min_k\MMSE(T_k).
\end{equation*}
\end{proposition}
\begin{proof}
\compactdisplays
Let's define $I_{12}\triangleq I(\h;T_1,T_2)$ and $I_k\triangleq I(\h;T_k)$. By the chain rule, $I_{12}=I_i+I(\h;T_j|T_i)$ for $i\ne j$. Given $T_i$, $\h\sim\CN(\cdot,\bm\Sigma_{\h|T_i})$ and $T_j$ is an independent-noise observation, so with the matrix-determinant lemma
\begin{align}
G&=I_{12}-\max\{I_1,I_2\}=\min\{I_{12}-I_1,\ I_{12}-I_2\}\nonumber\\
&=\min\big\{I(\h;T_2|T_1),\ I(\h;T_1|T_2)\big\},\nonumber\\
I(\h;T_j|T_i)&=\log_2\det\!\big(\I+\bm\Sigma_{\h|T_i}\mathbf B_j\big)\nonumber\\
&=\log_2\det\!\big(\I+\sigma_j^{-2}\mathbf A_j\bm\Sigma_{\h|T_i}\mathbf A_j^{H}\big).
\label{eq:p3a}
\end{align}
The matrix $\bm\Sigma_{\h|T_i}$ has the same range as $\Rh$, and a nonzero positive-semidefinite matrix added to $\I$ raises the determinant above $1$. Therefore, for $i\ne j$
\begin{align}
\mathbf A_j\bm\Sigma_{\h|T_i}\mathbf A_j^{H}\ne\bm0&\iff\mathbf A_j\Rh\ne\bm0 ,\nonumber\\
I(\h;T_j|T_i)&>0\qquad(\mathbf A_j\Rh\ne\bm0).
\label{eq:p3b}
\end{align}
Both terms of the minimum are therefore positive, so $G>0$. For the MMSE, we write $\bm\Sigma_1\triangleq\bm\Sigma_{\h|T_1}$. Then
\begin{align}
\mathbf C&\triangleq\sigma_2^2\I+\mathbf A_2\bm\Sigma_1\mathbf A_2^{H}\succ\bm0 ,\nonumber\\
\bm\Sigma_{\h|T_1,T_2}&=\bm\Sigma_1-\bm\Sigma_1\mathbf A_2^{H}\mathbf C^{-1}\mathbf A_2\bm\Sigma_1 ,\nonumber\\
\MMSE(T_1,T_2)&=\MMSE(T_1)-\tr\!\big[\bm\Sigma_1\mathbf A_2^{H}\mathbf C^{-1}\mathbf A_2\bm\Sigma_1\big]\nonumber\\
&<\MMSE(T_1),
\label{eq:p3c}
\end{align}
the trace being strictly positive since $\bm\Sigma_1\mathbf A_2^{H}\ne\bm0$. Exchanging the roles gives $\MMSE(T_1,T_2)<\MMSE(T_2)$, which proves the stated inequalities.
\end{proof}
{\bf Remark:} What separates this from Proposition~\ref{prop:suff} is \emph{independent noise} not the ranges of $\mathbf A_k$. Two noisy observations of the same subspace still give $G>0$ (noise averaging), whereas functions of one common $\y$ give $G\le\delta$. With independent noise, $T_1\perp T_2\mid\h$, so $\Omega=I(T_1;T_2)-I(T_1;T_2|\h)=I(T_1;T_2)\ge0$. Synergy ($\Omega<0$) cannot arise in this model.
Interleaving the pilots into two combs instantiates this. Each comb alone under-determines a non-bandlimited channel (an aliasing floor) and the union resolves it.

\subsection{Closed forms for linear-Gaussian agents} If agent $k$ observes $T_k=\mathbf A_k\h+\n_k$ with $\n_k\sim\CN(\bm 0,\sigma_k^2\I)$ independent, put $\mathbf B_k=\mathbf A_k^{H}\mathbf A_k/\sigma_k^2$. Then
\begin{align}
I(\h;T_{1:K})&=\log_2\det\!\Big(\I+\Rh\sum_{k}\mathbf B_k\Big),\nonumber\\
I(\h;T_k)&=\log_2\det(\I+\Rh\mathbf B_k),
\label{eq:closed}
\end{align}
so $G$ and the aggregate redundancy $R=\sum_kI(\h;T_k)-I(\h;T_{1:K})$ (and $\Omega$ for $K{=}2$) are computed from $\Rh$, the $\mathbf A_k$ and $\sigma_k^2$ alone, with no Monte-Carlo error. This is how $G$, $\Omega$ and $\kappa^\star$ are evaluated in Section~\ref{sec:validation}. The expression assumes \emph{independent} noise per agent. Under that assumption, adding an agent with $\mathbf B_2\ne\bm0$ raises $\sum_k\mathbf B_k$ and $G>0$ whenever $\mathbf A_k\Rh\ne\bm0$ (Proposition~\ref{prop:div}). It does \emph{not} apply to a \emph{common} observation, where the $T_k$ are functions of one $\y$ with one noise realization and Proposition~\ref{prop:suff} gives $G\le\delta$.

\begin{proposition}[Channel aging]\label{prop:aging}
\compactdisplays
Let the estimate be used on a later symbol whose channel is
\begin{equation*}
\h'=\rho\h+\sqrt{1-\rho^2}\,\mathbf w,\qquad\rho=J_0(2\pi f_D\Delta t),
\end{equation*}
where $\mathbf w\sim\CN(\bm 0,\Rh)$ is independent of $(\h,\y)$ and $\rho$ is the Clarke correlation. Then:
\begin{enumerate}
\item[(i)] the conditional mean is scaled by $\rho$, so the sufficient statistic is unchanged and $G=0$ for common observations still holds:
\begin{equation*}
\E[\h'|\y]=\rho\,\E[\h|\y];
\end{equation*}
\item[(ii)] the optimal aged-estimate error, an aging floor common to all agents, is
\begin{equation*}
\MMSE'=\rho^2\MMSE(\y)+(1-\rho^2)\tr\Rh ;
\end{equation*}
\item[(iii)] a fusion rule fitted on the observed symbol (implicitly $\rho{=}1$) is miscalibrated by the factor $\rho$, so its aged gain over the best single agent can be negative, whereas per-realization oracle selection uses the true $\h'$ and is not a cooperative scheme.
\end{enumerate}
\end{proposition}
\begin{proof}
\compactdisplays
Let's assume $\hat\h=\E[\h|\y]$. \emph{(i)} Since $\mathbf w$ is independent of $\y$, $\E[\h'|\y]=\rho\hat\h$, then it is a scalar multiple of the sufficient statistic. \emph{(ii)} The estimate $\rho\hat\h$ of $\h'$ has two uncorrelated error terms, so
\begin{align}
\h'-\rho\hat\h&=\rho(\h-\hat\h)+\sqrt{1-\rho^2}\,\mathbf w ,\nonumber\\
\E\|\h'-\rho\hat\h\|^2&=\rho^2\MMSE(\y)+(1-\rho^2)\tr\Rh ,
\label{eq:p4a}
\end{align}
which is the stated aging floor. \emph{(iii)} Let $\hat\h_k$ be the agent outputs and $\bm\omega^{\mathrm{obs}}=\arg\min_{\bm\omega}J(\bm\omega)$. Because $\mathbf w$ is independent of $(\h,\hat\h_k)$,
\begin{align}
J(\bm\omega)&\triangleq\E\Big\|\h-\sum_k\omega_k\hat\h_k\Big\|^2 ,\nonumber\\
J'(\bm\omega)&\triangleq\E\Big\|\h'-\sum_k\omega_k\hat\h_k\Big\|^2=\rho^2\,J(\bm\omega/\rho)+(1-\rho^2)\tr\Rh ,\nonumber\\
\bm\omega^{\mathrm{aged}}&=\rho\,\bm\omega^{\mathrm{obs}}\ne\bm\omega^{\mathrm{obs}}\qquad(\rho<1).
\label{eq:p4b}
\end{align}
Weights fitted on the observed symbol are thus off by the factor $\rho$, and the resulting aged error can exceed that of a single agent.
\end{proof}

\section{Simulations}\label{sec:sims}
\subsection{Computation speed analysis}\label{sec:decision}
Many agents need the same factorization of a structured matrix. With $f$ the one-time factorization cost and $a$ a per-agent apply, $K$ independent agents cost $C_{\mathrm{indep}}=K(f+a)$ and sharing the factorization costs $C_{\mathrm{coop}}=f+Ka$. Therefore
\begin{equation}
S=\frac{K(f+a)}{f+Ka}\ \xrightarrow[a/f\to0]{}\ K ,
\label{eq:speed}
\end{equation}
with \emph{bit-identical} outputs in total compute (throughput on a shared processor), sharing is a pure Pareto improvement for $K>1$. Under a latency (makespan) cost with dependencies, \eqref{eq:dag} applies instead and sharing can lengthen the critical path (Section~\ref{sec:cost}).

To fold accuracy and speed into one rule we measure information per unit compute, $\Lambda\triangleq\frac{I_{\mathrm{coop}}/C_{\mathrm{coop}}}{I_{\mathrm{indep}}/C_{\mathrm{indep}}}$, and cooperate iff $\Lambda>1$. With cost premium $\kappa=C_{\mathrm{coop}}/C_{\mathrm{indep}}$ and $I_{\mathrm{coop}}/I_{\mathrm{indep}}=1+G/I_{\mathrm{indep}}$,
\begin{equation}
\Lambda>1\iff\kappa<\kappa^\star\triangleq 1+\frac{G}{I_{\mathrm{indep}}} .
\label{eq:kstar}
\end{equation}
Table~\ref{tab:map} summarizes the policy. Under a common observation $\kappa^\star=1$, we never pay an accuracy premium to fuse, but cooperate when sharing is cheaper ($\kappa<1$, \eqref{eq:speed}) or resolves a nuisance. Under partitioned observation $\kappa^\star>1$.

\begin{table}[t]
\caption{Regime-to-action map implied by the criterion.}
\label{tab:map}
\centering\footnotesize
\resizebox{\columnwidth}{!}{\begin{tabular}{@{}lccl@{}}
\toprule
Regime & $G$ & $\kappa^\star$ & Cooperate for \\
\midrule
Common obs., sufficient agent, known $\sigma^2$ & $0$ & $1$ & speed only (shared factor)\\
Common obs., unknown $\sigma^2$ & $0$ & $1$ & nuisance share $+$ speed\\
Common obs., non-sufficient agents & $\le\delta$ & $\le1+\delta/I_{\mathrm{indep}}$ & small accuracy $+$ speed\\
Partitioned obs. & $>0$ & $1+\tfrac{G}{I_{\mathrm{indep}}}$ & accuracy $+$ speed\\
Aged estimate (mobility) & as above & as above & gains compressed by the aging floor\\
\bottomrule
\end{tabular}}
\end{table}

\subsection{Performance with Gaussian channels}\label{sec:validation}
Channels are drawn with NVIDIA Sionna~\cite{sionna} from the 3GPP TR~38.901 TDL-C model~\cite{tr38901} at $3.5$~GHz, $100$~MHz, $100$~ns RMS delay spread, over $N{=}32$ tones. $\Rh$ is the sample covariance of $M{=}4\times10^{4}$ realizations (effective rank $\approx3.7$) and SNR ranges from $-10$ to $30$~dB. Information quantities use closed-form log-determinants and MSEs are Monte-Carlo.

\begin{figure*}[t]
\centering
\includegraphics[width=\textwidth]{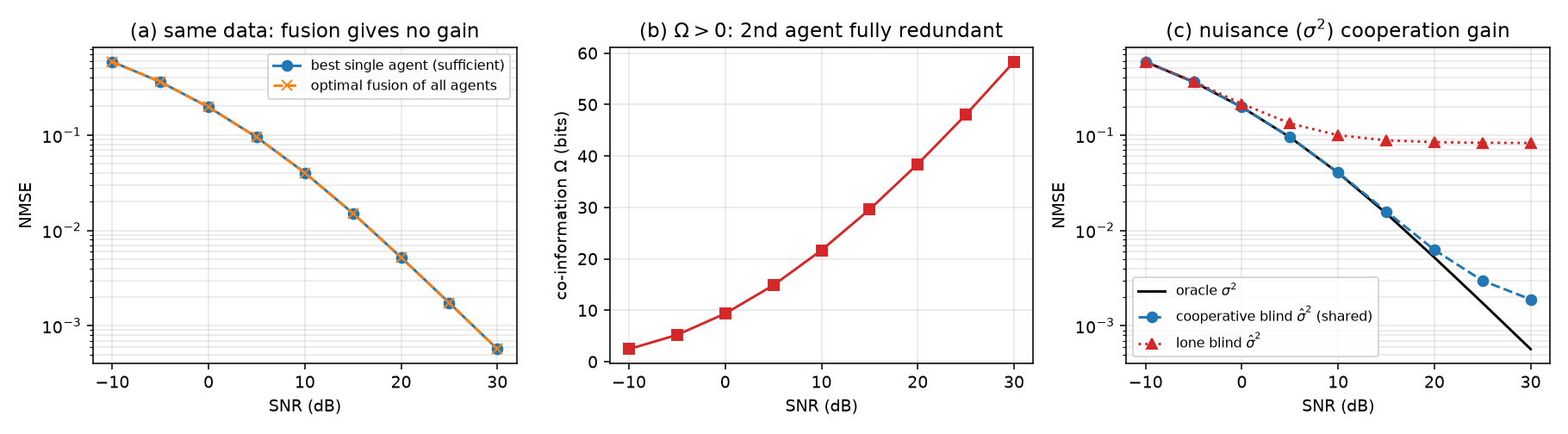}
\caption{Common observation. (a) Optimal fusion matches the best single (sufficient) agent to $0.004$~dB: $G=0$. (b) Co-information $\Omega>0$. (c) Nuisance cooperation: a partner's noise-subspace estimate recovers oracle accuracy and beats a lone agent by up to $16.4$~dB.}
\label{fig:A}
\end{figure*}

\emph{Common observation (Proposition~\ref{prop:suff}):} Fig.~\ref{fig:A}(a) demonstrates that the optimal linear fusion of \{LS, DFT, LMMSE\} coincides with the best single (sufficient LMMSE) agent to within $0.004$~dB at every SNR. For $\Omega>0$,  Fig.~\ref{fig:A}(b) demonstrates that the second agent is fully redundant. Fig.~\ref{fig:A}(c) isolates the cooperation that \emph{does} help (Proposition~\ref{prop:nuisance}): a partner estimates $\sigma^2$ on the channel-free delay bins and shares it. The cooperative estimator is within $\sim1$~dB of the oracle for $\mathrm{SNR}\le15$~dB and beats a lone agent, which must infer $\sigma^2$ from signal-bearing data by up to $16.4$~dB.

\begin{figure*}[t]
\centering
\includegraphics[width=0.49\textwidth]{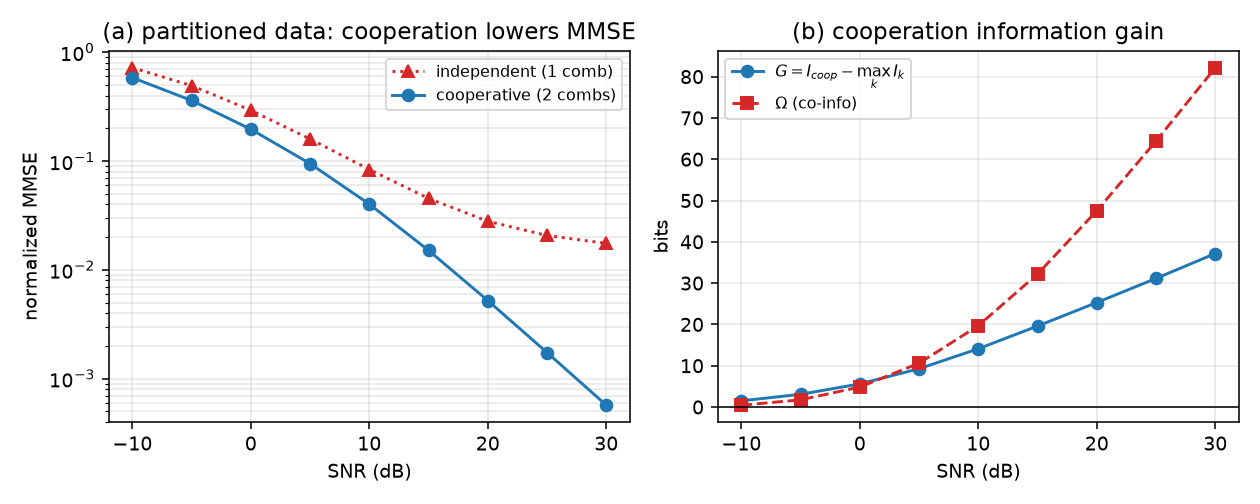}\hfill
\includegraphics[width=0.49\textwidth]{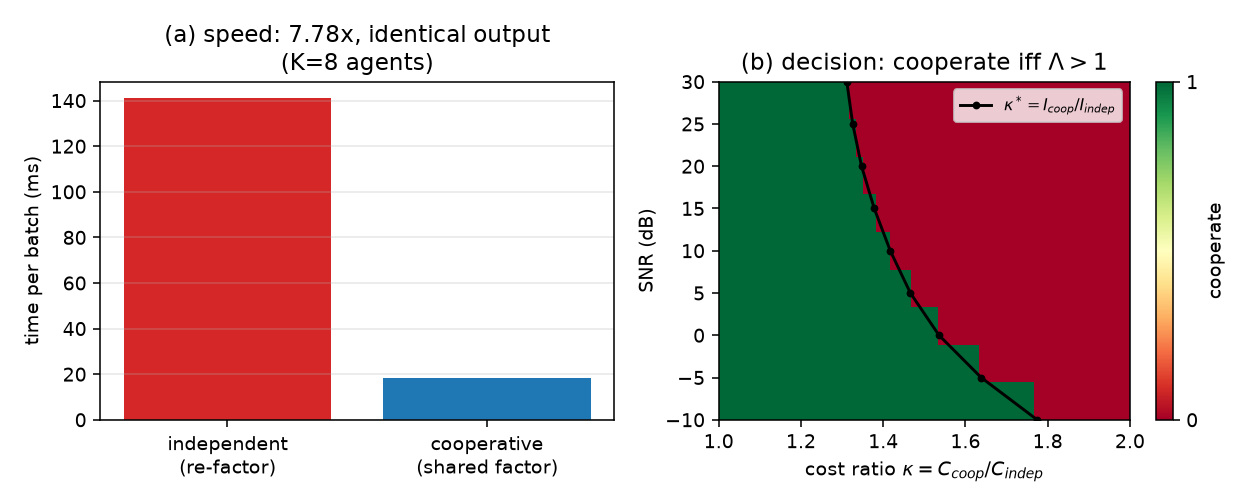}
\caption{Left: partitioned observation: (a) cooperating over two pilot combs lowers normalized MMSE by $0.9$--$14.9$~dB; (b) $G>0$ at all SNR. Right: (a) shared factorization gives $7.8\times$ at $K{=}8$ with identical output; (b) decision phase diagram, cooperate iff $\kappa<\kappa^\star=1+G/I_{\mathrm{indep}}$.}
\label{fig:BD}
\end{figure*}

\emph{Partitioned observation (Proposition~\ref{prop:div}):} Splitting the pilots into two interleaved combs and each handled by an independent LMMSE-interpolation agent, the cooperative estimate is $0.9$~dB below the best single comb at $-10$~dB, widening to $14.9$~dB at $30$~dB where a single comb hits its aliasing floor (Fig.~\ref{fig:BD}, left, panel a); $G>0$ at every SNR (left, panel b); $\Omega=I(T_1;T_2)\ge0$ as well (it cannot be negative for independent-noise observations), yet the union strictly dominates either part, which is why $G$, not $\Omega$, is the actionable quantity.

\emph{Computation sharing and the decision diagram:} Timing $K{=}8$ LMMSE agents (pilot dimension $256$) that share one eigen-factorization versus recomputing it. It is  $7.8$ times faster with bit-identical output, i.e.\ $97\%$ of the $K{=}8$ limit of \eqref{eq:speed} (Fig.~\ref{fig:BD}, right, panel a). The phase diagram of \eqref{eq:kstar} (right, panel b) uses the measured $G$ of the partitioned case. The boundary $\kappa^\star(\mathrm{SNR})$ moves right as SNR falls, so noisier observations justify a larger coordination premium.

\section{Use Case: Orchestrating a 3GPP Channel-Estimator Bank}\label{sec:usecase}
We now treat the estimator bank of Fig.~\ref{fig:arch} on a standardized channel as a use case of the theory, with each empirical mechanism read against its proposition (Table~\ref{tab:usecase}).

Our {setup is as follows.} We use comb-$4$ pilot OFDM with $N{=}128$ subcarriers ($N_p{=}32$), 5G-NR numerology $\mu{=}1$ ($30$~kHz), UMa channels from Sionna~\cite{sionna,tr38901} (power-normalized), $T{=}4000$ realizations, SNR $\{-10,0,10,20,30\}$~dB. $\mathbf R_{pp},\mathbf R_{ap}$ come from the same realization set, and the CNN is a ChannelNet-style residual denoiser~\cite{soltani} trained separately. The agents are those of Section~\ref{sec:model}. Unlike Section~\ref{sec:validation}, UMa channels are \emph{not} exactly Gaussian, which matters for Corollary~\ref{cor:deficit}. All use-case numbers use one fixed seed per experiment, a $50/50$ train/test split of the realizations for fitted quantities (fusion weights), Sionna~2.1 with its default TDL/UMa generators. 

\begin{table}[t]
\caption{Use case: theory prediction versus measurement (UMa bank, $N{=}128$, $N_p{=}32$).}
\label{tab:usecase}
\centering\scriptsize
\begin{tabular}{@{}p{1.75cm}p{2.9cm}p{2.9cm}@{}}
\toprule
Mechanism & Theory & Measured \\
\midrule
Shared eig. factorization & \eqref{eq:speed}: $S\to K$, exact output & $2.06\times$ ($K{=}10$ builds), error $9{\times}10^{-14}$ \\
Blind $\sigma^2$ from DFT tail & Prop.~\ref{prop:nuisance}: oracle $\le$ coop $\le$ lone & within $0.06$~dB of oracle ($\le10$~dB); $0.74$ @20, $2.54$ @30~dB \\
Linear fusion, linear agents & Cor.~\ref{cor:deficit}: $G=0$ (LMMSE sufficient for Gaussian) & $\le0.001$~dB ($\le10$~dB), $\le0.023$~dB @30~dB \\
Fusion incl.\ CNN & $G\le\delta$, $\delta>0$ for non-Gaussian UMa & up to $0.20$~dB @10~dB (Table~\ref{tab:bridge}) \\
Fusion under aging & Prop.~\ref{prop:aging}: floor $(1-\rho^2)$, $G{=}0$, weights miscalibrated & scaled LMMSE $=$ theory within $0.03$~dB; fusion $\approx0\to-0.1$~dB (Table~\ref{tab:aging}) \\
Dependency DAG & critical path $=$ longest chain & unchanged (CNN $\approx87$~s $\gg$ producers) \\
\bottomrule
\end{tabular}
\end{table}

\subsection{Shared factorization: a speed mechanism}\label{sec:speed}
Independent operation builds one matrix inverse (LMMSE) per SNR point  and one eigendecomposition (SVD-LMMSE). The shared path computes one eigendecomposition of $\mathbf R_{pp}$ and reuses it since $(\mathbf R_{pp}+\sigma^2\I)^{-1}=\mathbf U\,\mathrm{diag}(1/(\lambda_i+\sigma^2))\mathbf U^H$ with $\mathbf R_{pp}=\mathbf U\bm\Lambda\mathbf U^H$. Over $400$ filter rebuilds on the $5$-point SNR grid with an online setting where $\mathbf R$ is re-estimated. The shared path takes $0.54$~s versus $1.12$~s, a $2.06$ times speed-up with maximum filter deviation $9\times10^{-14}$ (Fig.~\ref{fig:share}c). In the notation of \eqref{eq:speed} there are $K{=}10$ factorizations independently (2 agents $\times$ 5 SNRs) against one shared, and inverting \eqref{eq:speed} at $S{=}2.06$ gives an implied apply-to-factor cost ratio $a/f\approx0.75$: with $N_p{=}32$ and $N{=}128$, the two matrix products per rebuild are comparable to the factorization, unlike the large-$N_p$ Gaussian test ($7.8\times$, $a/f\ll1$). A flop count supports this value. A dense symmetric eigendecomposition of $\mathbf R_{pp}$ costs roughly $c_e N_p^3$ flops with $c_e\approx9$--$10$ (reduction, solve and back-transformation with eigenvectors), while the two products that rebuild a filter, $\mathbf R_{ap}\mathbf U$ and $(\cdot)\,\mathbf U^{H}$ with a diagonal rescaling in between, cost $\approx4NN_p^2$ (two flops per multiply-add, the same convention as $c_e$). Hence
\begin{equation}
\frac{a}{f}\Big|_{\mathrm{flops}}\approx\frac{4N}{c_eN_p}\approx1.7\quad(N{=}128,\ N_p{=}32),
\label{eq:aoverf}
\end{equation}
the same order as the $0.75$ implied by the measured speed-up; the flop ratio is about twice larger because dense matrix products run at a higher fraction of peak than a symmetric eigensolver. Therefore, the \emph{time} ratio is lower than the flop ratio. In the Gaussian timing, by contrast, an apply is a matrix--vector product on $16$ observations of dimension $256$ ($\approx32N^2$ flops) against $c_eN^3$, so $a/f\approx0.014$ by the same count and $0.004$ as implied by the measured $7.78$ times at $K{=}8$. Therefore, the speed-up approaches $K$ when applying a shared factorization is much cheaper than computing it. The benefit therefore grows with $N_p$ and with the density of the $\sigma^2$ grid.

\subsection{Shared blind noise variance: a nuisance gain}\label{sec:blind}
The LMMSE family nominally requires $\sigma^2$. With the IDFT scaled by $1/N_p$ each out-of-window bin has power $\sigma^2/N_p$, so a median statistic over the outer half of the tail, robust to leakage near the window edge, gives
\begin{equation}
\hat\sigma^2=\frac{N_p}{\ln2}\,\mathrm{median}_{k\ge\max(L,N_p/2)}|g_k|^2 .
\label{eq:blindsig}
\end{equation}
Feeding $\hat\sigma^2$ into \eqref{eq:lmmse} gives a blind LMMSE (Table~\ref{tab:blind}, Fig.~\ref{fig:share}a): within $0.06$~dB of oracle for SNR~$\le10$~dB and $0.74$~dB at $20$~dB. The robust median improves on the naive mean by $1$--$2$~dB at high SNR where signal leakage dominates the tail and both over-regularize. This is the ordering of Proposition~\ref{prop:nuisance}; the Gaussian test of Section~\ref{sec:validation} shows the lone-agent side of the inequality ($16.4$~dB).

\begin{table}[t]
\caption{Blind (shared DFT) vs.\ oracle $\sigma^2$: LMMSE NMSE [dB], UMa.}
\label{tab:blind}
\centering\small
\begin{tabular}{rrrrr}
\toprule
SNR [dB] & $\hat{\sigma}^2$ err [dB] & oracle & blind & gap \\
\midrule
$-10$ & $+0.03$ & $-2.29$ & $-2.29$ & $0.000$ \\
$0$   & $+0.24$ & $-7.12$ & $-7.12$ & $0.000$ \\
$10$  & $+1.67$ & $-13.56$ & $-13.50$ & $0.057$ \\
$20$  & $+6.29$ & $-20.12$ & $-19.38$ & $0.736$ \\
$30$  & $+14.99$ & $-24.31$ & $-21.78$ & $2.537$ \\
\bottomrule
\end{tabular}
\end{table}

\subsection{Fusion and the sufficiency deficit: a bridge experiment}\label{sec:fusion}
\begin{figure*}[!t]
\centering
\includegraphics[width=\textwidth]{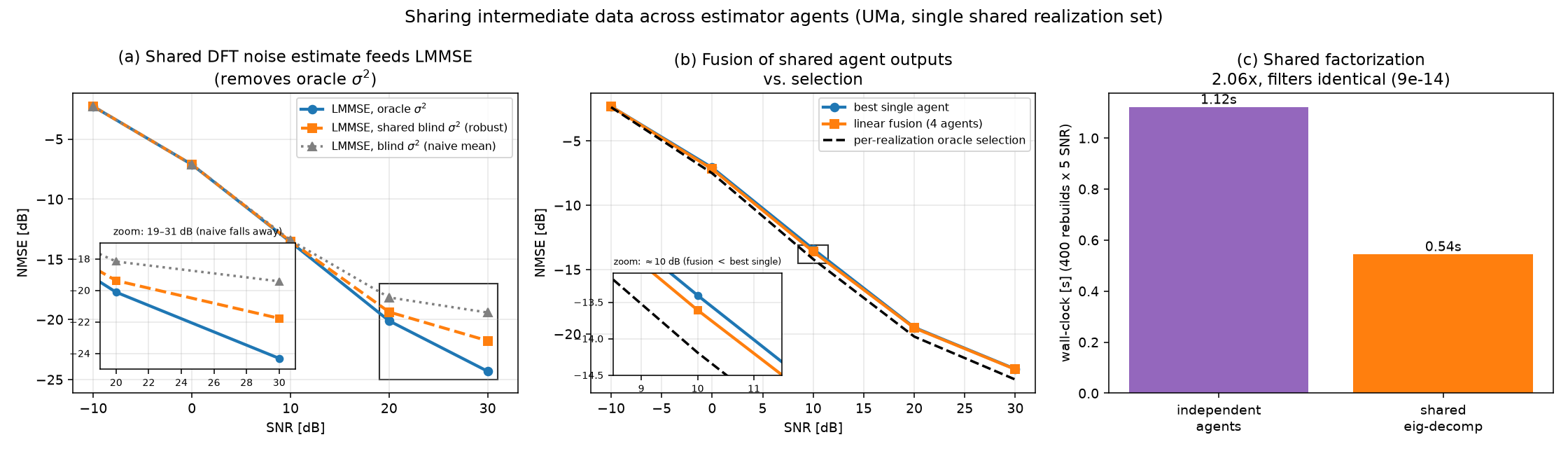}
\caption{Use case: sharing intermediates across estimator agents on a shared UMa realization set ($T{=}4000$, $N{=}128$, $N_p{=}32$). (a) Blind noise-variance estimate from the shared DFT tail drives near-oracle LMMSE up to moderate SNR; the robust median beats the naive mean. (b) Linear fusion of agent outputs beats the best single agent but not the per-realization oracle selection. (c) One shared eigendecomposition reproduces every LMMSE-family filter ($9\times10^{-14}$) at $2.06\times$ the throughput.}
\label{fig:share}
\end{figure*}

Independence lets the orchestrator \emph{select} one agent; sharing lets it \emph{fuse} several. We fit per-SNR linear weights over the agents' outputs on a training half and evaluate on a held-out half. Fusing LS, DFT, LMMSE and CNN beats the best single agent at every SNR, peaking at $+0.20$~dB at $10$~dB (Fig.~\ref{fig:share}b), yet stays above the per-realization oracle selection ($-13.61$ vs.\ $-14.19$~dB at $10$~dB). Corollary~\ref{cor:deficit} predicts \emph{where} this gain comes from, and a bridge experiment tests it: Table~\ref{tab:bridge} and Fig.~\ref{fig:bridge}c fuse (i) only the three linear agents and (ii) all four. The linear fusion gains essentially nothing ($\le0.001$~dB up to $10$~dB, $\le0.023$~dB at $30$~dB, the residue of finite-sample weight fitting), because a linear combination of linear estimates is itself linear and LMMSE is the best linear estimator. All of the $0.20$~dB comes from adding the \emph{non-linear} CNN, the only agent able to exploit the non-Gaussian structure of UMa that Gaussian LMMSE ignores, i.e.\ part of the sufficiency deficit $\delta$. Fusion is thus not a free benefit of cooperation: it is bounded by $\delta$, and absent for a Gaussian model (Section~\ref{sec:validation}). Per-realization oracle selection, by contrast, uses ground truth and is a bound, not a cooperative scheme.

\begin{table}[t]
\caption{Bridge: gain [dB] of linear fusion over the best single agent (UMa, held-out half).}
\label{tab:bridge}
\centering\small
\resizebox{\columnwidth}{!}{\begin{tabular}{@{}lccccc@{}}
\toprule
SNR [dB] & $-10$ & $0$ & $10$ & $20$ & $30$\\
\midrule
fuse \{LS, DFT, LMMSE\} & $0.001$ & $0.000$ & $0.001$ & $0.012$ & $0.023$\\
fuse \{LS, DFT, LMMSE, CNN\} & $0.004$ & $0.112$ & $0.202$ & $0.042$ & $0.026$\\
\bottomrule
\end{tabular}}
\end{table}

\subsection{Cost of sharing: the dependency DAG}\label{sec:cost}
Sharing breaks the premise that agents share no state: it induces a dependency DAG whose makespan is the longest path rather than the maximum over independent tasks. For this bank the penalty is negligible because the expensive agent is \emph{downstream} of cheap producers. The CNN ($\approx87$~s for the sweep) dwarfs LS ($0.11$~s), DFT ($0.03$~s) and each LMMSE filter ($\approx0.02$~s). Therefore, LS$\to$LMMSE$\to$CNN adds $\mathcal O(0.1~\mathrm{s})$ to a path fixed by the CNN and data-parallel sharding across realizations is unaffected. Sharing would hurt only in a bank of comparably-priced agents where the added dependencies lengthen the critical path in proportion. In the model of \eqref{eq:speed}, this is the regime in which the coordination premium $\kappa$ exceeds $\kappa^\star$.

\subsection{Mobility: channel aging up to 120~m/s}\label{sec:doppler}
Mobility is the regime that matters for vehicular links, and it is where Proposition~\ref{prop:aging} applies. We generate TDL-C channels ($300$~ns RMS delay spread) at $f_c{=}3.5$~GHz; the bank estimates symbol~$0$ and the estimate is \emph{reused} on symbol~$6$ ($\approx214\,\mu$s later at $\mu{=}1$), so UE motion decorrelates the target ($\rho=J_0(2\pi f_D\Delta t)$ for an ideal Clarke spectrum and the reuse NMSE grows with speed. We sweep $0$--$120$~m/s (max Doppler $1.4$~kHz) at $20$~dB SNR. The correlation $\rho$ measured on the generated channels falls to $0.18$ at $120$~m/s, below the ideal-Clarke value $J_0=0.29$; all aging results use the \emph{measured} $\rho$.

\begin{figure*}[t]
\centering
\includegraphics[width=\textwidth]{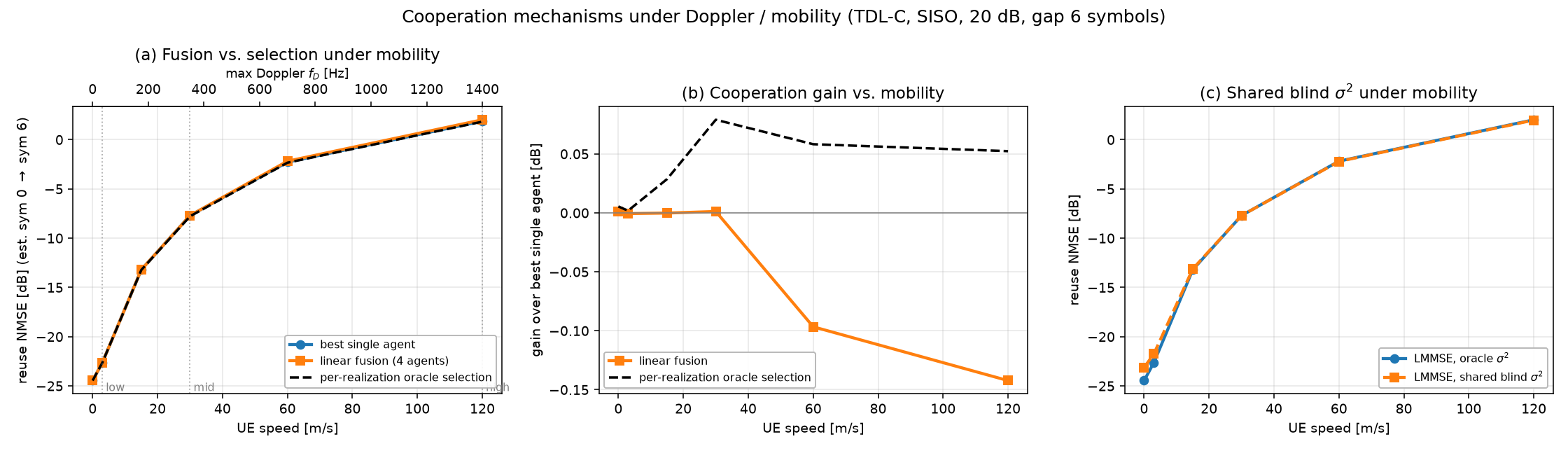}
\caption{Cooperation under mobility (TDL-C, SISO, $20$~dB; estimate on symbol~$0$ reused on symbol~$6$). (a) Reuse NMSE vs.\ speed: the aging floor dominates and the best agent switches from LMMSE to CNN. (b) Cooperation gain over the best single agent: fixed fusion vanishes and turns slightly negative; oracle selection keeps a small edge. (c) Shared blind-$\sigma^2$ LMMSE stays within $\sim0.1$~dB of oracle across mobility.}
\label{fig:doppler}
\end{figure*}

The reuse NMSE climbs from $-24.5$~dB at rest to $+1.9$~dB at $120$~m/s (Fig.~\ref{fig:doppler}a), the aging floor $(1-\rho^2)\tr\Rh$ of Proposition~\ref{prop:aging}(ii) overwhelming the estimation error. The best single agent changes identity, from LMMSE (matched statistics win when aging is small) to the CNN (more robust once the target is largely decorrelated); fusion and oracle selection track it closely. The cooperation gain (Fig.~\ref{fig:doppler}b) matches Proposition~\ref{prop:aging}(iii): fixed fusion adds nothing at low mobility and turns slightly negative ($\approx-0.1$~dB) once aging dominates, since weights fit to the observed symbol cannot anticipate the decorrelated one, while the unrealizable oracle selection keeps $+0.03$ to $+0.08$~dB. The shared blind $\sigma^2$ behaves differently (Fig.~\ref{fig:doppler}c): the DFT-tail estimate is a per-symbol quantity independent of how fast the channel moves, so blind LMMSE stays within $\sim0.1$~dB of oracle for all $v\ge15$~m/s; the only appreciable gap ($\approx1.3$~dB) is at rest, where the small estimation error lets the high-SNR over-regularization of Section~\ref{sec:blind} surface. The nuisance gain survives mobility; the fusion gain does not.

\begin{figure*}[t]
\centering
\includegraphics[width=\textwidth]{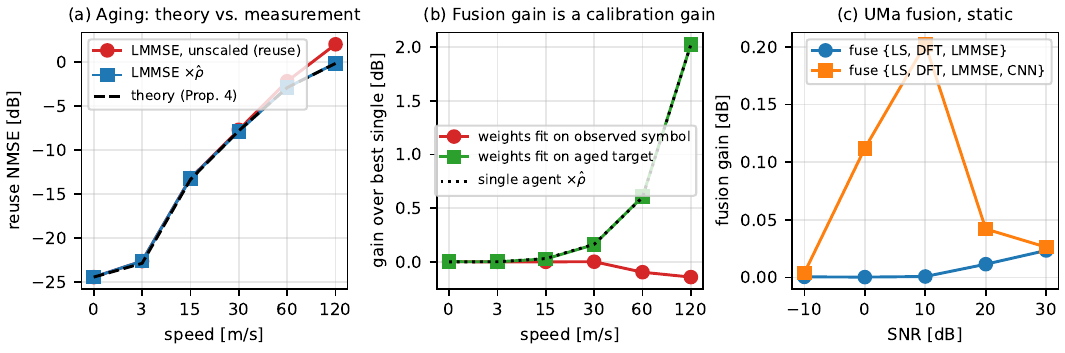}
\caption{Bridge experiments. (a) The optimal aged estimate is $\hat\rho$ times the sufficient estimate: measured and closed-form NMSE agree within $0.03$~dB, while the unscaled reuse estimate is $2.2$~dB worse at $120$~m/s. (b) Fusion weights fitted on the aged target match a single agent multiplied by $\hat\rho$, so the gain is a calibration, not a cooperation. (c) On static UMa, linear fusion of linear agents gains $\le0.023$~dB; adding the CNN gives up to $0.20$~dB.}
\label{fig:bridge}
\end{figure*}

 We also {tested Proposition~\ref{prop:aging} with some experiment.} A bridge experiment on the same TDL-C sweep checks the aging analysis directly (Table~\ref{tab:aging}, Fig.~\ref{fig:bridge}a,b). The measured correlation $\rho$ falls from $1$ to $0.18$ (the ideal-Clarke values at $15,30,60,120$~m/s are $0.99,0.95,0.79,0.29$). Scaling the LMMSE estimate by the measured $\rho$ reproduces the closed-form optimum $\rho^2e_0+(1-\rho^2)$ to within $0.03$~dB at every speed ($-0.14$~dB at $120$~m/s, which equals the aging floor), whereas the unscaled estimate that a reuse pipeline would use is $2.2$~dB worse at $120$~m/s and $0.7$~dB worse at $60$~m/s. Fusion weights fitted on the \emph{aged} target reach the same optimum ($-0.15$~dB), those fitted on the observed symbol do not ($+2.02$~dB). The gain of calibrated fusion over the unscaled best single agent ($\approx2.2$~dB at $120$~m/s) is therefore a \emph{calibration} gain that a single agent obtains by multiplying its output by $\hat\rho$, not a cooperation gain: $G$ stays $0$, exactly as Proposition~\ref{prop:aging}(i) states.

\begin{table}[t]
\caption{Channel aging (TDL-C, $20$~dB, estimate reused $214\,\mu$s later): reuse NMSE [dB] of the LMMSE agent.}
\label{tab:aging}
\centering\small
\resizebox{\columnwidth}{!}{\begin{tabular}{@{}rcccccc@{}}
\toprule
$v$ [m/s] & $\rho$ & unscaled & $\rho$-scaled & theory & floor & fusion fit on aged\\
\midrule
$0$ & $1.00$ & $-24.46$ & $-24.46$ & $-24.46$ & -- & $-24.46$\\
$15$ & $0.98$ & $-13.20$ & $-13.23$ & $-13.36$ & $-13.70$ & $-13.23$\\
$30$ & $0.92$ & $-7.70$ & $-7.86$ & $-7.81$ & $-7.89$ & $-7.86$\\
$60$ & $0.70$ & $-2.18$ & $-2.88$ & $-2.91$ & $-2.92$ & $-2.88$\\
$120$ & $0.18$ & $+2.02$ & $-0.14$ & $-0.14$ & $-0.14$ & $-0.15$\\
\bottomrule
\end{tabular}}
\end{table}

\section{Meta-Orchestration: Deploying the Criterion}\label{sec:meta}
A meta-orchestrator (Fig.~\ref{fig:arch}) turns \eqref{eq:kstar} into an online policy. Its observables are the pilot count $N_p$ and the number $D$ of noise levels to serve (configuration), an SNR estimate $\hat\gamma=1/\hat\sigma^2$ from the shared DFT tail~\eqref{eq:blindsig}, a mobility gauge $\hat\rho=J_0(2\pi\hat f_D\Delta t)$ from two pilot-bearing symbols, and the profiled agent runtimes $\{t_a\}$, from which the premium $\kappa$ of each candidate cooperation is computed. The policy follows from the propositions and the use case:
\begin{itemize}
\item \textbf{Factorization sharing}: When the LMMSE family has $\ge2$ members or $D>1$, then it is always exact. When $\kappa<1$ in total compute by \eqref{eq:speed}, its added dependency must still satisfy the makespan and deadline test of \eqref{eq:dag}.
\item \textbf{Blind-$\sigma^2$ sharing} (Proposition~\ref{prop:nuisance}):  When the oracle $\sigma^2$ is unavailable and $\hat\gamma\lesssim10$~dB, then the gap to oracle is $\le0.06$~dB. When it is above $\approx15$~dB, the tail over-regularizes and the policy reverts to a direct estimate (mobility-insensitive ).
\item \textbf{Output fusion}: It occurs only if the bank contains a non-sufficient agent (a sufficiency deficit $\delta>0$), $\kappa<\kappa^\star=1+\delta/I_{\mathrm{indep}}$, and $\hat\rho\to1$. As $\hat\rho$ falls, Proposition~\ref{prop:aging}(iii) says fixed weights lose their calibration, so the policy reverts to independent selection.
\item \textbf{Partitioned observations} (several combs or antennas): They cooperate while $\kappa<\kappa^\star$ which grows as SNR falls.
\item \textbf{Global independence:} It is by default when the producers are not cheap relative to the heavy agent (Section~\ref{sec:cost}).
\end{itemize}
Cooperate-or-not thus becomes a measurement, $\kappa$ against $\kappa^\star$, rather than a design-time constant.

Our solution proposes several mechanisms depending on the dependency DAG.
With a set $\mathcal M$ of candidate mechanisms (factorization sharing, noise sharing, fusion, \dots), each adds a dependency edge. For the chosen subset $\mathcal S$, the cooperative cost is the makespan of the DAG,
\begin{equation}
C_{\mathrm{coop}}(\mathcal S)=\max_{\pi\in\mathrm{paths}(\mathcal S)}\sum_{a\in\pi}t_a\ \Big/\ K_w ,
\label{eq:dag}
\end{equation}
with $K_w$ workers sharding the realizations. While $C_{\mathrm{indep}}=\max_at_a/K_w$; the information term $I_{\mathrm{coop}}(\mathcal S)=I_{\mathrm{indep}}+\sum_{m\in\mathcal S}G_m$ adds the gains (an upper bound when gains overlap). The orchestrator maximizes $\Lambda(\mathcal S)$ over subsets which for the few mechanisms here is an enumeration. In the vehicular setting a \emph{deadline} is added: a subset is admissible only if its latency does not exceed the channel coherence time, $C_{\mathrm{coop}}(\mathcal S)\le T_c\approx0.423/f_D$ (about $12$~ms at $3$~m/s and $0.3$~ms at $120$~m/s for $f_c{=}3.5$~GHz). Mechanisms that are exact and cheap pass this test trivially; heavy ones such as a CNN may not at high speed, so the deadline, not accuracy, can make independence the right choice there.

$I_{\mathrm{indep}}$ and $G$ are not observed directly, but each is a function of quantities the receiver already holds. For linear-Gaussian agents \eqref{eq:closed} gives them from the covariance estimate $\hat{\mathbf R}_{\h}$ updated from past realizations, the known pilot operators $\mathbf A_k$ and the blind $\hat\sigma^2$. A plug-in estimate is consistent and its error shrinks with the number of realizations used for $\hat{\mathbf R}_{\h}$. For a non-linear agent the sufficiency deficit $\delta$ in Corollary~\ref{cor:deficit} is not available in closed form and a conservative practice is to \emph{measure} the held-out improvement of the fused over the best single output as in Table~\ref{tab:bridge}, and enable fusion only when this exceeds its confidence interval. The premium $\kappa$ is obtained by profiling $\{t_a\}$ once per platform. None of these requires ground truth at run time, except the held-out fusion check which is run offline.

\begin{figure}[t]
\centering\footnotesize
\fbox{\begin{minipage}{0.94\columnwidth}
\textbf{Algorithm 1} Online meta-orchestration (per estimation interval)\\[2pt]
\textbf{Input:} pilots $\y$, candidate mechanisms $\mathcal M$, profiled costs $\{t_a\}$, workers $K_w$.\\
1.\ Estimate $\hat\sigma^2$ from the DFT tail (eq.~\eqref{eq:blindsig}); $\hat\gamma\gets1/\hat\sigma^2$. Estimate $\hat\rho$ from two pilot symbols and $f_D$, $T_c\gets0.423/\hat f_D$.\\
2.\ For each $m\in\mathcal M$ obtain $\hat G_m$ ($0$ for exact mechanisms and for common-observation fusion with a sufficient agent; $\le\hat\delta$ otherwise; $>0$ for partitioned data) and its dependency edges.\\
3.\ For each subset $\mathcal S$ compute $C_{\mathrm{coop}}(\mathcal S)$ by \eqref{eq:dag}; discard $\mathcal S$ with $C_{\mathrm{coop}}>T_c$.\\
4.\ Choose $\mathcal S^\star=\arg\max\Lambda(\mathcal S)$; if $\Lambda(\mathcal S^\star)\le1$ return $\mathcal S^\star=\emptyset$ (independent).\\
5.\ If $\hat\rho<1$ multiply the output by $\hat\rho$ (aging calibration); apply $\mathcal S^\star$ and fuse or select.
\end{minipage}}
\caption{The deployable decision rule.}
\label{fig:algo}
\end{figure}

\begin{table}[t]
\caption{Illustrative decisions of Algorithm~1 for the UMa bank, from the measured gains. F: factorization sharing; B: blind $\sigma^2$; U: output fusion (held-out gain $\ge0.05$~dB); S: aging scaling by $\hat\rho$. Direct = estimate $\sigma^2$ without the DFT tail.}
\label{tab:decisions}
\centering\scriptsize
\resizebox{\columnwidth}{!}{%
\begin{tabular}{@{}rrcccc@{}}
\toprule
$v$ [m/s] & $T_c$ & $0$~dB & $10$~dB & $20$~dB & $30$~dB\\
\midrule
$0$   & $\infty$ & F,B,U & F,B,U & F, direct & F, direct\\
$3$   & $12$~ms  & F,B,U,S & F,B,U,S & F, direct, S & F, direct, S\\
$30$  & $1.2$~ms & F,B,S & F,B,S & F, direct, S & F, direct, S\\
$120$ & $0.3$~ms & F,B,S & F,B,S & F, direct, S & F, direct, S\\
\bottomrule
\end{tabular}}
\end{table}
The table shows how the rule behaves. The exact mechanism F is always on and B follows the SNR threshold and is mobility-insensitive. U survives only where $\hat\rho\approx1$ and the held-out gain exists (here $0$ and $10$~dB), S is added as soon as $\hat\rho<1$, and at $120$~m/s the $0.3$~ms coherence time would additionally exclude any agent whose latency exceeds it, a platform-dependent check that is the reason the deadline appears in Algorithm~1.

\section{Implications for Vehicular Systems}
Three consequences are specific to mobile links. First, the aging calibration of Proposition~\ref{prop:aging} is a free, single-agent improvement. A mobility gauge $\hat\rho$ available from two pilot-bearing symbols or from Doppler side information, recovers $\approx2.2$~dB at $120$~m/s without any cooperation. Therefore, it should be applied before judging a cooperative scheme. Second, because cooperation gains are bounded by the aging floor $(1-\rho^2)\tr\Rh$, at high speed the dependable mechanisms are the exact and nuisance ones, while accuracy-seeking fusion is not worth its dependencies. Third, partitioned observations are natural in vehicular networks (several antennas, roadside units or pilot combs) where Proposition~\ref{prop:div} applies and $G>0$ always. The measured $\kappa^\star=1+G/I_{\mathrm{indep}}$ is largest at low SNR, so a larger coordination premium is justified there in information terms. The \emph{accuracy} gain however, is largest at high SNR where each comb alone hits its aliasing floor ($14.9$~dB at $30$~dB versus $0.9$~dB at $-10$~dB). Cooperation among nodes holding different pilots is thus the case that pays on accuracy, most visibly at high SNR. The coherence-time deadline of Algorithm~1 limits which of these mechanisms can run.

\section{Discussion and Limitations}
The criterion reconciles two folk intuitions. ``Cooperation always helps'' is false for accuracy under a common measurement (Proposition~\ref{prop:suff}). Further, ``independence is cheaper'' is false once a shared factorization exists~\eqref{eq:speed}. The decisive variables are whether agents hold \emph{different} data (controls $G$), whether a nuisance is poorly identified by a lone agent (controls the nuisance MSE gain of Proposition~\ref{prop:nuisance}), the sufficiency deficit of the best agent (bounds fusion), and the cost premium $\kappa$ (controls $\Lambda$). In the vehicular setting the aging floor compresses all accuracy gains, leaving the exact and nuisance mechanisms as the dependable ones.

Our analysis has its {limitations.} The propositions are proved for Gaussian channels and linear-Gaussian observations. The non-Gaussian UMa statement of Corollary~\ref{cor:deficit} is supported by the bridge experiment and it is not proven analytically and $\delta$ was not computed directly. The use-case numbers come from a single UMa model, one numerology and one CNN. The speed ratios are CPU wall-clock for $N_p{=}32$. The aging analysis assumes Clarke correlation with a Gaussian innovation, a SISO link and a single reuse lag. It  does not include vehicular non-stationarity or hardware impairments. Cost is modeled by wall-clock rather than by hardware-specific latency.

\section{Conclusion}
We gave an information-theoretic criterion for when estimation agents should cooperate: the cooperation information gain $G$, the co-information $\Omega$ and the cost-normalized efficiency $\Lambda$, with the threshold $\kappa^\star=1+G/I_{\mathrm{indep}}$ and the bound $G\le\delta$ from the sufficiency deficit. A Gaussian Sionna study confirms the regime split, and a 3GPP UMa estimator bank reproduces every mechanism: a shared factorization ($2.06\times$) and a shared noise estimate (within $0.06$~dB of oracle) are free wins. Fusion of linear agents is worthless and the $0.20$~dB gain of fusing a CNN is the sufficiency deficit of Gaussian LMMSE on a non-Gaussian channel. Under Doppler up to $120$~m/s the nuisance gain persists while fixed fusion loses calibration. The practical recipe is to keep the agents independent for throughput, share their cheap intermediates for exactness and practicality, fuse outputs only where a sufficiency deficit exists and the channel is quasi-static, and let a meta-orchestrator test $\kappa<\kappa^\star$ online. Computing $\delta$ and fusing with realization- and mobility-adaptive weights are the natural next steps.


\bibliographystyle{IEEEtran}
\bibliography{refs}

\end{document}